\documentclass[twocolumn,tighten,twocolappendix]{aastex631}
\usepackage{amsmath}
\usepackage{graphicx}

\begin{document}

\title{From Photon Rings to Spacetime Curvature}

\author[0009-0006-0070-1888]{Kiana Salehi}
\email{ksalehi@perimeterinstitute.ca}
\affiliation{Perimeter Institute for Theoretical Physics, 31 Caroline Street North, Waterloo, ON, N2L 2Y5, Canada}
\affiliation{Department of Physics and Astronomy, University of Waterloo, 200 University Avenue West, Waterloo, ON, N2L 3G1, Canada}
\affiliation{Waterloo Centre for Astrophysics, University of Waterloo, Waterloo, ON N2L 3G1, Canada}

\author[0000-0002-3351-760X]{Avery E. Broderick}
\email{abroderick@perimeterinstitute.ca}
\affiliation{Perimeter Institute for Theoretical Physics, 31 Caroline Street North, Waterloo, ON, N2L 2Y5, Canada}
\affiliation{Department of Physics and Astronomy, University of Waterloo, 200 University Avenue West, Waterloo, ON, N2L 3G1, Canada}
\affiliation{Waterloo Centre for Astrophysics, University of Waterloo, Waterloo, ON N2L 3G1, Canada}

\begin{abstract}
A critical photon orbit is an unstable bound null geodesic around a compact object. Photons passing sufficiently close to this orbit can complete different numbers of half-orbits before escaping, producing a sequence of increasingly lensed images known as photon rings. Their relative spacing is governed by a Lyapunov exponent that characterizes the radial instability of the critical orbit. We establish a geometric interpretation of this exponent for polar observers in a general stationary, axisymmetric spacetime with separable geodesic motion. We compare the linearized Hamilton--Jacobi equations with the geodesic-deviation equation projected onto the directions transverse to the ray. In the nonrotating limit, the instability is purely governed by the radial component of the Riemann tensor along the critical null geodesic. In rotating spacetimes, the growth rate is determined by the both radial component of the Riemann tensor along the critical null geodesic and the rotation of the spacetime. Accumulating this growth over a polar half-orbit reproduces the photon-ring Lyapunov exponent and recovers the nonrotating result as the spin vanishes. Our construction requires neither Einstein's field equations nor a specific alternative theory of gravity. These results provide a geometric framework for interpreting photon-ring measurements as constraints on strong-field spacetime geometry.
\end{abstract}


\section{Introduction}

Recent horizon-scale observations of the supermassive black holes at the centers of M87 and the Milky Way by the Event Horizon Telescope (EHT) have opened a new avenue for probing gravity in the strong-field regime \citep{M87_PaperI,M87_PaperII,M87_PaperIII,M87_PaperIV,M87_PaperV,M87_papperVI,SgpaperI,SgpaperII,SGpaperIII,SgpaperIV,SgpaperV,SgpaperVI}. General relativity has successfully described gravitational phenomena across a wide range of scales, from Solar System tests to observations of black holes. Nevertheless, unresolved questions about gravity in extreme conditions continue to motivate tests of its strong-field predictions and of alternative theories of gravity. Developing model-agnostic observational probes of strong-field spacetime is therefore important.

One promising direction of probes is associated with the critical photon region surrounding a compact object. This region consists of unstable bound null orbits \citep{Hilbert1917,Darwin1959,Teo2003,Salehi2024}. Light rays passing sufficiently close to these orbits can remain near the critical region for an extended interval before escaping toward a distant observer. Rays that execute different numbers of half-orbits around the compact object produce a sequence of increasingly lensed images, commonly referred to as higher-order photon rings\citep{Luminet1979,Johnson2020,HimwichEtAl2020}. These rings accumulate near the critical curve, which marks the boundary of the black hole shadow in a distant observer's image plane. Their positions and morphology are determined by light propagation through the spacetime and can therefore encode information about its geometry \citep{Bardeen1973,Luminet1979,Johnson2020,Broderick2006, Salehi2024,Salehi2025}.

In particular, the relative separation of highly lensed rings is controlled by a Lyapunov exponent, $\gamma$, which quantifies the radial instability of the critical photon orbit \citep{Cardoso2009}. The critical photon orbit is the unstable bound null geodesic at radius $r_\gamma$. Its image on the observer's sky, the critical curve of radius $\rho_\gamma$, marks the boundary of the shadow, and successive rings converge exponentially onto this curve at a rate set by $\gamma$. Recent work has shown that this exponent can be estimated from the relative spacing of only the first few photon rings \citep{Salehi2025b}, which makes it a potentially accessible probe of strong-field geometry even if future very-long-baseline interferometric observations resolve only a limited number of higher-order rings. The exponent is therefore an observable: it follows from measured ring positions on the observer's sky, which do not depend on the choice of spacetime coordinate. When $\gamma$ is calculated for a given spacetime, however, it is written in terms of the metric functions and their radial derivatives at the critical radius. Although these ingredients depend on the choice of coordinates, $\gamma$, as a physical observable, must admit a gauge-invariant description. What is not apparent from this expression is which invariant geometric quantities govern the instability.

How neighboring null rays separate can be described by $\gamma$ as they circulate near the critical orbit. That relative motion is governed by the geodesic deviation equation, whose source is the Riemann tensor \citep[see, e.g.,][]{MisnerEtAl1973}. The relative acceleration between nearby rays is therefore a tidal effect, the null analogue of the tidal force between freely falling particles, and it is set by spacetime curvature rather than by any choice of coordinates. Photon-orbit instability has been explicitly related to tidal
curvature in spherically symmetric spacetimes
\citep{KocherlakotaEtAl2024Hotspots}, in Kerr
\citep{Fransen2023}, and in a class of rotating spacetimes
admitting a Killing--Yano tensor \citep{Giataganas2024}.
Here, we investigate this connection for polar observers
in the broader Johannsen family of stationary, axisymmetric
spacetimes with separable geodesic motion, without assuming
the existence of a Killing--Yano tensor.

We derive an explicit geometric representation
of the photon-ring Lyapunov exponent accumulated over a polar
half-orbit in a general stationary, axisymmetric
spacetime introduced by \cite{Johannsen2013,Salehi2024}.
We compare the linearized Hamilton--Jacobi equations with
the screen-projected geodesic-deviation equation.
In the nonrotating limit, the relation between the Lyapunov exponent and the tidal curvature is straightforward and we see that the Lyapunov exponent is directly related to the radial component of the Riemann tensor along the geodesic. 
In the rotating case, it is more complicated but still we see the similar relation.

The remainder of this paper is organized as follows. In \autoref{sec:geometric_observables}, we review nearly bound photon trajectories and define their Lyapunov exponent. In \autoref{sec:tidal_effect}, we formulate their transverse instability through the screen-projected geodesic-deviation equation. In ~\autoref{sec:lyapunov_floquet}, we relate the Lyapunov exponent to the tidal matrix in both nonrotating and rotating spacetimes. We summarize our conclusions in ~\autoref{sec:conclusion}.

\section{Photon Rings in a General Axisymmetric Spacetime}
\label{sec:geometric_observables}

To establish a relationship between the photon-ring Lyapunov exponent and spacetime curvature without choosing a particular theory of gravity, we work with the broad class of stationary, axisymmetric spacetimes with separable geodesic motion introduced by Johannsen \citep{Johannsen2013}. We employ and summarize the framework of \citep{Salehi2024} which reformulates the spacetime introduced by \citet{Johannsen2013}. This reformulation is particularly helpful since it connects the arbitrary metric functions to the spacetime features in a model agnostic way \citep[see Section 3 in][]{Salehi2024}. 

The metric takes the form
\begin{equation}
\begin{split}
ds^2={}&
-\frac{\widetilde{\Sigma}N^2}
{\left(r-Fa^2\sin^2\theta\right)^2}
\left(dt-a\sin^2\theta\,d\phi\right)^2
\\
&+\frac{\widetilde{\Sigma}\sin^2\theta}
{\left(r-Fa^2\sin^2\theta\right)^2}
\left(aF\,dt-r\,d\phi\right)^2
\\
&+\frac{\widetilde{\Sigma}}{r^2}
\frac{B^2}{N^2}\,dr^2
+\widetilde{\Sigma}\,d\theta^2,
\label{eq:metric}
\end{split}
\end{equation}
where
\begin{equation}
\widetilde{\Sigma}
=r^2+a^2\cos^2\theta+f(r).
\end{equation}
Here \(N(r)\), \(B(r)\), \(F(r)\), and \(f(r)\) are arbitrary functions of the radial coordinate. Different choices of these functions reproduce a variety of stationary, axisymmetric spacetimes; examples are listed in Table~1 of \cite{Salehi2024}. In the remainder of this section, we review the behavior of null rays near the compact objects in these spacetimes, restricting our discussion to the essential results needed for the present work. A more detailed discussion can be found in \cite{Salehi2024}.

The separability of the Hamilton--Jacobi equation implies the existence of three conserved quantities: the energy \(E\), the azimuthal angular momentum \(L_z\), and the Carter constant \(Q\) \citep{Carter1968}. After rescaling the conserved quantities by the photon energy and setting \(E=1\), the null geodesic equations may be written as

\begin{align}
\widetilde{\Sigma}\frac{dt}{d\lambda}
&=
-a\left(a\sin^2\theta-L_z\right)
+\frac{r}{\sqrt{\Delta}N(r)}P,
\\
\widetilde{\Sigma}\frac{dr}{d\lambda}
&=
\pm\frac{rN(r)}{\sqrt{\Delta}\,B(r)}
\sqrt{\mathcal R(r)},
\\
\widetilde{\Sigma}\frac{d\theta}{d\lambda}
&=
\pm\sqrt{\Theta(\theta)},
\\
\widetilde{\Sigma}\frac{d\phi}{d\lambda}
&=
-\left(a-\frac{L_z}{\sin^2\theta}\right)
+\frac{aF(r)}{N(r)\sqrt{\Delta}}P,
\label{eq:HJ}
\end{align}
where \(\lambda\) is an affine parameter and
\begin{align}
\mathcal R(r)
&\equiv
P^2-\Delta\left[(L_z-a)^2+Q\right],
\\
\Theta(\theta)
&\equiv
Q+(L_z-a)^2
-\frac{\left(L_z-a\sin^2\theta\right)^2}{\sin^2\theta},
\\
P
&\equiv
\frac{\sqrt{\Delta}}{N(r)}
\left[r-aF(r)L_z\right],
\end{align}
with \(\Delta=r^2-2Mr+a^2\).

\subsection{Critical Photon Orbit}

A stationary axisymmetric black-hole spacetime can possess a critical photon region consisting of spherical bound null orbits. Photons on these trajectories remain at a fixed radial coordinate while moving in the polar and azimuthal directions, and hence satisfy \(\dot r=\ddot r=0\).

For an observer on the rotation axis, only rays with vanishing azimuthal angular momentum, \(L_z=0\), reach the observer's image plane \citep{Bardeen1973,Salehi2024}.. Imposing \(L_z=0\) and the spherical-orbit conditions gives
\begin{equation}
r_\gamma
=
\frac{N(r_\gamma)}{N'(r_\gamma)},
\label{eq:critical_radius}
\end{equation}
and
\begin{equation}
Q_\gamma
=
\frac{r_\gamma^2}{N(r_\gamma)^2}-a^2.
\label{eq:critical_Q}
\end{equation}
Throughout this work, a subscript \(\gamma\) indicates evaluation at \(r=r_\gamma\).

The radius of the critical curve in the image plane of a polar observer is
\begin{equation}
\rho_\gamma
\equiv
\sqrt{Q_\gamma+a^2}
=
\frac{r_\gamma}{N_\gamma}.
\label{eq:critical_curve_radius}
\end{equation}
This marks the boundary of the central brightness depression in the images of compact objects, widely known as the shadow size \citep{Synge1966,Bardeen1973}.

\subsection{Subsequent Photon Rings and the Lyapunov Exponent}
\label{subsec:Subsequent_Photon_Rings}

Because the critical photon orbit is unstable, photons that begin close to it remain nearby for only a finite interval before escaping. The closer a photon begins to the critical orbit, the longer it remains nearby and the more half-orbits it completes. A distant observer therefore sees a sequence of higher-order images labeled by \(n\), the number of photon half-orbits completed before escape \citep{Luminet1979}.

The radial instability controls the exponential convergence
of these successive photon rings toward the critical curve
\citep{Johnson2020,GrallaLupsasca2020Lensing}.To determine the instability of a nearly bound trajectory, we introduce a small radial deviation \(\delta r\) from the critical orbit and linearize the radial equation of motion mentioned in \autoref{eq:HJ} at \(r=r_\gamma\), which yields to,

\begin{equation}
\frac{d\delta r}{d\theta}
=
\gamma_\theta(\theta)\,\delta r,
\label{eq:gamma_theta}
\end{equation}
where
\begin{equation}
\gamma_\theta(\theta)
=
\frac{\rho_\gamma}
{\sqrt{\rho_\gamma^2-a^2\sin^2\theta}}
H_\gamma
\label{eq:local_gamma}
\end{equation}
and
\begin{equation}
H_\gamma
=
\frac{N_\gamma^{3/2}}{N_\gamma'}
\left(-\frac{N_\gamma''}{B_\gamma^2}\right)^{1/2}.
\label{eq:H_gamma}
\end{equation}
The angular factor in \autoref{eq:local_gamma} describes the variation of the local growth rate along the orbit, while \(H_\gamma\) depends only on the radial properties of the critical orbit. 

Integrating \autoref{eq:gamma_theta} over a photon half-orbit gives the net amplification of the growing radial deviation,
\begin{equation}
\delta r_n
=
\delta r_0e^{\gamma n},
\label{eq:ring_growth}
\end{equation}
where \(n\) is the number of half-orbits and
\begin{equation}
\gamma
=
2K(m)H_\gamma,
\qquad
m\equiv\frac{a^2}{\rho_\gamma^2}.
\label{eq:gamma}
\end{equation}
Here the complete elliptic integral of the first kind is defined using the parameter \(m\):
\begin{equation}
K(m)
\equiv
\int_0^{\pi/2}
\frac{d\vartheta}{\sqrt{1-m\sin^2\vartheta}}.
\end{equation}
Consequently, the growth law describes the separation of neighboring trajectories near the critical orbit. Rays contributing to progressively higher image orders must remain near that orbit for longer, and therefore occupy progressively narrower intervals around the critical curve on the observer’s screen.

\section{Tidal Effects along the Critical Photon Orbit}
\label{sec:tidal_effect}
Building on the photon-ring framework reviewed in
Section~\ref{sec:geometric_observables}, we now develop
a geometric description of the critical orbit's radial
instability in terms of tidal curvature.
The instability of the critical photon orbit can also be studied through the relative motion of neighboring null geodesics. Let \(x_\gamma^\mu(\lambda)\) denote the critical spherical null geodesic, with affinely parametrized tangent vector, $\boldsymbol k_\gamma$, whose components are
\begin{equation}
k_\gamma^\mu
\equiv
\frac{dx_\gamma^\mu}{d\lambda}.
\end{equation}
For the polar rays considered here,
\begin{equation}
r=r_\gamma,
\qquad
k_\gamma^r=0,
\qquad
k_{\gamma\phi}=L_z=0,
\end{equation}
while \(\theta=\theta(\lambda)\) varies along the orbit.
A neighboring null geodesic can be written to linear order as
\begin{equation}
x^\mu(\lambda)
=
x_\gamma^\mu(\lambda)+\xi^\mu(\lambda),
\end{equation}
where \(\xi^\mu\) are the coordinate components of the
deviation vector \(\boldsymbol{\xi}\). Bold symbols denote
geometric objects, while indexed symbols denote their
components in a chosen basis. We adopt the curvature convention for which its evolution is
\begin{equation}
\frac{D^2\xi^\mu}{D\lambda^2}
=
-R^\mu{}_{\nu\alpha\beta}
k_\gamma^\nu\xi^\alpha k_\gamma^\beta,
\label{eq:jacobi_coordinate}
\end{equation}
\citep{Pirani1956}.
 
The four components of \(\xi^\mu\) do not all represent
physical transverse separation. A component of $\boldsymbol{\xi}$ parallel to
$\boldsymbol{k_\gamma}$ shifts the comparison point along the ray
without changing its transverse position. The transverse separation is described by two components in a
two-dimensional screen basis which is known as Sachs screen
\citep{Sachs1961,Seitz1994}.

Because $\boldsymbol{k_\gamma}$ is null, it does not uniquely determine this transverse plane. We introduce a second null vector \(\ell^\mu\) satisfying
\begin{equation}
\ell_\mu\ell^\mu=0,
\qquad
k_{\gamma\mu}\ell^\mu=-1.
\end{equation}
The Sachs screen is orthogonal to both \(k_\gamma^\mu\) and \(\ell^\mu\). We describe it using two orthonormal basis vectors \(e^\mu{}_{(A)}\) satisfying
\begin{equation}
\begin{aligned}
k_{\gamma\mu}e^\mu{}_{(A)}&=0,
&\ell_\mu e^\mu{}_{(A)}&=0,\\
g_{\mu\nu}e^\mu{}_{(A)}e^\nu{}_{(B)}&=\delta_{AB}. &&
\end{aligned}
\end{equation}
{Here \(A,B\) label the two screen directions.

For the polar critical orbit, \(k_\gamma^r=0\) makes the radial coordinate direction orthogonal to \(k_\gamma^\mu\), while \(k_{\gamma\phi}=L_z=0\) makes the azimuthal coordinate direction orthogonal to it. A convenient local screen basis is therefore
\begin{equation}
e^\mu{}_{(\hat r)}
=
\frac{\delta^\mu_r}{\sqrt{g_{rr}}},
\qquad
e^\mu{}_{(\hat\phi)}
=
\frac{\delta^\mu_\phi}{\sqrt{g_{\phi\phi}}}.
\label{eq:rphi_screen_basis}
\end{equation}
Let \(\boldsymbol{\xi}_\perp\) denote the screen projection
of \(\boldsymbol{\xi}\). In terms of the geometric basis vectors
\(\boldsymbol e_{(A)}\), whose spacetime components are
\(e^\mu{}_{(A)}\),
\begin{equation}
\boldsymbol{\xi}_\perp
=\xi^{(A)}\boldsymbol e_{(A)},
\qquad
\xi^{(A)}=e_{(A)\mu}\xi^\mu.
\end{equation}
We denote its component column in the chosen screen basis by
the unbolded symbol \(\xi\):
\begin{equation}
\xi
\equiv
\begin{pmatrix}
\xi^{(\hat r)}\\[2pt]
\xi^{(\hat\phi)}
\end{pmatrix}
=
\begin{pmatrix}
\sqrt{g_{rr}}\,\delta r\\[4pt]
\displaystyle
\sqrt{g_{\phi\phi}}\,\delta\phi
\end{pmatrix}.
\label{eq:screen_separation}
\end{equation}
Projecting the Riemann tensor onto the Sachs screen defines
the tidal operator \(\boldsymbol{\mathcal T_{\perp}}\), with screen components
\begin{equation}
\mathcal T_{(A)(B)}
\equiv
R_{\mu\nu\alpha\beta}
e^\mu{}_{(A)}k_\gamma^\nu
e^\alpha{}_{(B)}k_\gamma^\beta
\bigg|_{r=r_\gamma}.
\label{eq:optical_tidal_matrix}
\end{equation}
Screen indices are raised and lowered with \(\delta_{(A)(B)}\).
The operator acts as
\(\boldsymbol{\mathcal T_\perp}(\boldsymbol e_{(B)})
=\mathcal T^{(A)}{}_{(B)}\boldsymbol e_{(A)}\).
In the basis of \autoref{eq:rphi_screen_basis}, its symmetric
matrix representation is \(\mathcal T\equiv(\mathcal T^{(A)}{}_{(B)})\):
\begin{equation}
\mathcal T
=
\begin{pmatrix}
\displaystyle
\frac{R_{r\nu r\beta}k_\gamma^\nu k_\gamma^\beta}{g_{rr}}
&
\displaystyle
\frac{R_{r\nu\phi\beta}k_\gamma^\nu k_\gamma^\beta}
{\sqrt{g_{rr}g_{\phi\phi}}}
\\[10pt]
\displaystyle
\frac{R_{\phi\nu r\beta}k_\gamma^\nu k_\gamma^\beta}
{\sqrt{g_{rr}g_{\phi\phi}}}
&
\displaystyle
\frac{R_{\phi\nu\phi\beta}k_\gamma^\nu k_\gamma^\beta}{g_{\phi\phi}}
\end{pmatrix}_{r=r_\gamma}.
\label{eq:rphi_tidal_matrix}
\end{equation}

The basis in \autoref{eq:rphi_screen_basis} is orthonormal but is not generally parallel transported. Its rotation within the screen is described by
\begin{equation}
\Omega^{(A)}{}_{(B)}
\equiv
e_{(A)\mu}\nabla_{\boldsymbol{k}} e^\mu{}_{(B)},
\label{eq:screen_connection}
\end{equation}
where $\nabla_{\boldsymbol{k}} \equiv k_\gamma^\mu\nabla_\mu$. These are connection coefficients for the chosen screen basis.
Orthonormality implies \(\Omega_{(A)(B)}=-\Omega_{(B)(A)}\), so their
matrix \(\Omega\equiv(\Omega^{(A)}{}_{(B)})\) is,
\begin{equation}
\Omega
=
\begin{pmatrix}
0&-\omega\\
\omega&0
\end{pmatrix},
\qquad
\omega
=
e_{(\hat\phi)\mu}\nabla_{\boldsymbol{k}} e^\mu{}_{(\hat r)}.
\label{eq:screen_connection_matrix}
\end{equation}
For the stationary, axisymmetric spacetime used in this work the rotation rate is
\begin{equation}
\omega = \frac{k_\gamma^t\partial_r g_{t\phi} +k_\gamma^\phi\partial_r g_{\phi\phi}}{2\sqrt{g_{rr}g_{\phi\phi}}}\bigg|_{r=r_\gamma}.
\label{eq:omega_metric} 
\end{equation}
The rotation rate in \autoref{eq:omega_metric}
determines the connection matrix \(\Omega\). Therefore,
covariant derivative along the ray projected on
the screen gives
\begin{equation*}
e_{(A)\mu}\nabla_{\boldsymbol{k}}\!\left(\xi^{(B)}e^\mu{}_{(B)}\right)
=
\dot\xi^{(A)}+\Omega^A{}_B\xi^{(B)}.
\end{equation*}
where dots denote derivatives with respect to \(\lambda\) and its matrix representation is,
\begin{equation}
\left[\frac{\mathcal D\boldsymbol{\xi}_\perp}{D\lambda}\right]_e=\dot{\xi}
+\Omega \xi.
\label{eq:screen_covariant_derivative}
\end{equation}
Here $\left[\frac{\mathcal D\boldsymbol{A}}{D\lambda}\right]_e$ represents the covariant derivative of $\boldsymbol{A}$ in the rotating screen basis.
Projecting \autoref{eq:jacobi_coordinate} onto the screen gives
the geometric equation
\begin{equation}
\frac{\mathcal D^2\boldsymbol{\xi}_\perp}{D\lambda^2}
=
-\boldsymbol{\mathcal T_\perp} \cdot \boldsymbol{\xi}_\perp.
\label{eq:screen_tidal_covariant}
\end{equation}
To derive the right hand side of this equation in the rotating screen basis,
apply \autoref{eq:screen_covariant_derivative} a second time:
\begin{equation*}
\left[\frac{\mathcal D^2\boldsymbol{\xi}_\perp}{D\lambda^2}\right]_e
=
\left(\frac{d}{d\lambda}+\Omega\right)
\left(\dot\xi+\Omega\xi\right).
\end{equation*}
Expanding the derivative, including the variation of
\(\Omega\) along the ray, yields
\begin{equation}
\ddot\xi
+2\Omega\dot\xi
+\left(\dot\Omega+\Omega^2\right)\xi
=
-\mathcal T\xi.
\label{eq:screen_rotating}
\end{equation}
The matrix \(\mathcal T\) represents the tidal operator
\(\boldsymbol{\mathcal T}\), whereas \(\Omega\) describes the
rotation of the arbitrary screen basis.

\section{Geometrical Interpretation}
\label{sec:lyapunov_floquet}

In the previous sections, we investigated the instability of the critical null orbit using two separated approaches: linearizing the deviation in the equations of motion about \(r=r_\gamma\) and studying curvature-induced geodesic deviation. In this section, we establish the connection between these approaches and examine what the Lyapunov exponent reveals about the spacetime curvature along the critical orbit.

Along a critical spherical orbit, all radial functions are evaluated at \(r=r_\gamma\). The remaining dependence of the tidal system occurs through the periodic polar motion \(\theta(\lambda)\). \autoref{eq:screen_rotating} is therefore a linear differential equation with periodic coefficients.

\subsection{Nonrotating Spacetime}

We begin with the nonrotating limit. When \(a=0\),
\(g_{t\phi}=0\), and the polar critical orbit with
\(L_z=0\) has \(k_\gamma^\phi=0\). Thus,
\autoref{eq:omega_metric} gives
\begin{equation}
\omega=0,
\qquad
\Omega=0.
\end{equation}
Consequently, in the chosen radial--azimuthal screen basis,
the screen-covariant derivative reduces to an ordinary
derivative of the screen components:
\begin{equation}
\left[
\frac{\mathcal D\boldsymbol{\xi}_\perp}{D\lambda}
\right]_e
=
\frac{d\xi}{d\lambda},
\qquad
\left[
\frac{\mathcal D^2\boldsymbol{\xi}_\perp}{D\lambda^2}
\right]_e
=
\frac{d^2\xi}{d\lambda^2}.
\end{equation}

The tidal matrix is also constant along the critical orbit,
so the deviation equations decouple in its eigenbasis.
Let \(t_i\) be an eigenvalue of
\(\boldsymbol{\mathcal T}\) and \(q_i\) the deviation
component along the corresponding eigenvector.
Then \autoref{eq:screen_tidal_covariant} gives,
\begin{equation}
\ddot q_i=-t_iq_i.
\label{eq:constant_tidal_mode}
\end{equation}
A negative tidal eigenvalue, therefore, produces exponential growth with rate \(\sqrt{-t_i}\), whereas a positive tidal eigenvalue produces bounded oscillations.

For \(a=0\), the tidal matrix is
\begin{equation}
\mathcal T
=
\begin{pmatrix}
\displaystyle
\frac{r_\gamma^4}
{\widetilde\Sigma_\gamma^{,2}N_\gamma}
\frac{N_\gamma''}{B_\gamma^2}
&0
\\[10pt]
0&
\displaystyle
\frac{r_\gamma^2}
{\widetilde\Sigma_\gamma^{,2}N_\gamma^2}
\end{pmatrix}.
\label{eq:T_nonrotating}
\end{equation}
Its radial eigenvalue is
\begin{equation}
t_r
\equiv
\frac{R_{r k r k}}{g_{rr}}=
\frac{r_\gamma^4}
{\widetilde\Sigma_\gamma^{,2}N_\gamma}
\frac{N_\gamma''}{B_\gamma^2}.
\label{eq:radial_tidal_eigenvalue}
\end{equation}
where $R_{r k r k}=R_{r\nu r\beta}k_\gamma^\nu k_\gamma^\beta$ is the radial component of the Riemann tensor projected along the null critical geodesic.
For an unstable photon orbit, \(N_\gamma''<0\), so \(t_r<0\). The growing radial solution is consequently
\begin{equation}
\xi^{(\hat r)}(\lambda)
=
v_r e^{\sqrt{-t_r}\,\lambda}.
\label{eq:radial_growth_nonrotating}
\end{equation}

The affine-parameter interval associated with one half-orbit is
\begin{equation}
\Lambda_\gamma
=
\frac{\pi\widetilde\Sigma_\gamma}{\rho_\gamma}
=
\pi\widetilde\Sigma_\gamma N_\gamma',
\label{eq:affine_half_nonrotating}
\end{equation}
where \(\rho_\gamma=1/N_\gamma'\) in the nonrotating limit. The net radial growth over one half-orbit is, therefore,
\begin{equation}
\gamma
=
\Lambda_\gamma\sqrt{-t_r}
=
\pi\widetilde\Sigma_\gamma N_\gamma'\sqrt{-R_{rkrk}/g_{rr}}\bigg|_{r=r_\gamma}
=
\pi H_\gamma.
\label{eq:gamma_nonrotating_tidal}
\end{equation}
The details are given in \autoref{app:nonrotating_tidal}.
The geometric significance of this result is that the
radial tidal eigenvalue is a coordinate-invariant
projection of the Riemann tensor. This is made explicit
by identifying the radial tidal eigenvalue with
\begin{equation}
\begin{split}
t_r
&=R_{\hat r k\hat r k}\\
&\equiv
R_{\mu\nu\alpha\beta}
e^\mu{}_{(\hat r)}k_\gamma^\nu
e^\alpha{}_{(\hat r)}k_\gamma^\beta
=\left.\frac{R_{rkrk}}{g_{rr}}\right|_{r=r_\gamma}.
\end{split}
\end{equation}
This contraction evaluates the Riemann tensor along
the geometrically defined radial unit vector and
the critical null tangent, and is therefore independent
of the coordinates used to represent them.
In our coordinates,
\(e^\mu{}_{(\hat r)}=\delta^\mu_r/\sqrt{g_{rr}}\),
so the two radial unit vectors supply the factor
\(1/g_{rr}\). Although \(R_{rkrk}\) and \(g_{rr}\)
individually depend on the radial coordinate,
their ratio represents this invariant projection.

The affine half-orbit interval \(\Lambda_\gamma\)
is also independent of the spacetime coordinates,
with its normalization fixed by \(E=1\).
Thus, \autoref{eq:gamma_nonrotating_tidal} expresses
the observable photon-ring exponent entirely
in terms of geometrically defined quantities:
\begin{equation}
\gamma^{\,2}
=-\Lambda_\gamma^2 R_{\hat r k\hat r k}.
\end{equation}
Thus, the relative spacing of photon rings therefore probes
the coordinate-invariant radial tidal curvature
along the critical null orbit, in units set by
its affine half-orbit interval.

\subsection{General Axisymmetric Spacetime}
\label{sec:rotating_conformal}

The photon-ring Lyapunov exponent characterizes the radial amplification of neighboring null trajectories over a polar half-orbit. Since a smooth, positive conformal rescaling preserves these trajectories up to reparametrization, this accumulated exponent can be calculated using an auxiliary conformal metric. Here, we exploit this freedom to choose a representative.

The metric in \autoref{eq:metric} contains the common
conformal factor $\widetilde\Sigma$. We therefore define
\begin{equation}
\bar g_{\mu\nu}
\equiv\frac{g_{\mu\nu}}{\widetilde\Sigma},
\qquad
d\tau\equiv\frac{d\lambda}{\widetilde\Sigma},
\label{eq:rotating_conformal_metric}
\end{equation}
assuming $\widetilde\Sigma>0$ in a neighborhood of the
critical orbit. This choice removes the $\theta$ dependence of the radial metric coefficient and makes the radial growth rate constant with respect to the conformal affine parameter at the critical orbit. The corresponding tangent is
\begin{equation}
\bar k^\mu
\equiv\frac{dx^\mu}{d\tau}
=\widetilde\Sigma k^\mu,
\qquad
\bar\nabla_{\bar{\boldsymbol{k}}}\bar k^\mu=0.
\label{eq:rotating_conformal_tangent}
\end{equation}
Thus $\tau$ is affine for $\bar g_{\mu\nu}$.
Moreover,
$\bar g_{\mu\nu}\bar k^\nu=g_{\mu\nu}k^\nu$,
so the energy and azimuthal angular momentum retain their
original values.

To connect the conformal construction with the radial
instability derived in \autoref{subsec:Subsequent_Photon_Rings}, we express the
previously obtained growing mode in terms of $\tau$,
which is affine parameter for $\bar g_{\mu\nu}$.
Keeping the conserved quantities at their critical
values,
$E=1$, $L_z=0$, and $Q=Q_\gamma$,
the definition $d\tau=d\lambda/\widetilde\Sigma$
and the polar equation in \autoref{eq:HJ} give,
\begin{equation}
\frac{d\theta}{d\tau}
=
\widetilde\Sigma\frac{d\theta}{d\lambda}
=
\sqrt{\rho_\gamma^2-a^2\sin^2\theta},
\label{eq:rotating_conformal_polar}
\end{equation}
where we choose the branch with increasing polar angle.
Combining this with \autoref{eq:gamma_theta}
and \autoref{eq:local_gamma} yields
\begin{equation}
\frac{d\delta r}{d\tau}
=
\frac{d\theta}{d\tau}
\frac{d\delta r}{d\theta}
=
\rho_\gamma H_\gamma\,\delta r
\equiv\nu_\gamma\,\delta r.
\end{equation}
Thus, the growing mode has a constant rate
\(\nu_\gamma=\rho_\gamma H_\gamma>0\)
with respect to the conformal affine parameter, with
\begin{equation}
\nu_\gamma^2
=
\rho_\gamma^2H_\gamma^2
=
-\frac{r_\gamma^4N_\gamma''}
{N_\gamma B_\gamma^2}.
\label{eq:rotating_conformal_rate}
\end{equation}
Since $\nu_\gamma$ is constant along the critical
orbit, this scenario also satisfies
\begin{equation}
\frac{d^2\delta r}{d\tau^2}
=
\nu_\gamma^2\,\delta r.
\label{eq:rotating_conformal_radial_growth}
\end{equation}
This is the growth rate we will compare with the
screen-projected geodesic-deviation equation
of the conformal metric.

Applying \autoref{eq:screen_rotating} to the conformal
metric and taking its radial component gives (see
\autoref{app:conformal_radial_deviation} for the derivation)
\begin{equation}
\frac{d^2X}{d\tau^2}
={}
\left(\bar\omega^2-\bar{\mathcal T}_{rr}\right)X
+2\bar\omega\frac{dY}{d\tau}
+
\left(
\frac{d\bar\omega}{d\tau}
-\bar{\mathcal T}_{r\phi}
\right)Y.
\label{eq:rotating_conformal_coupled}
\end{equation}
where,
\begin{equation}
X\equiv\bar e_{(\hat r)\mu}\xi^\mu
=\sqrt{\bar g_{rr}}\,\delta r,
\qquad
Y\equiv\bar e_{(\hat\phi)\mu}\xi^\mu,
\label{eq:rotating_conformal_components}
\end{equation}
and 
$$
\bar\omega
=
\bar e_{(\hat\phi)\mu}
\bar\nabla_{\bar{\boldsymbol{k}}}\bar e^\mu{}_{(\hat r)}.
$$
Here the $\bar{\mathcal T}_{\hat r\hat r}$ and
$\bar{\mathcal T}_{\hat r\hat\phi}$ are orthonormal screen
components. The unbolded symbols $X$ and $Y$ demonstrate
deviation components, and $\bar\omega$ shows the rotation
coefficient of the chosen screen basis.

For the perturbations considered here, the azimuthal
angular momentum remains fixed at $L_z=0$.
The linearized constraint $\delta L_z=0$ therefore
relates $dY/d\tau$ to $X$ and $Y$.
Substituting this relation into
\autoref{eq:rotating_conformal_coupled}, the terms
proportional to $Y$ cancel identically, leaving
\begin{equation}
\frac{d^2X}{d\tau^2}
=
-\left(
\bar{\mathcal T}_{rr}+3\bar\omega^2
\right)X,
\label{eq:rotating_conformal_decoupled}
\end{equation}
which only leaves the radial displacement to influence the radial deviation acceleration (see \autoref{app:conformal_radial_deviation} for a detailed derivation).

Comparing
\autoref{eq:rotating_conformal_radial_growth}
and \autoref{eq:rotating_conformal_decoupled}, we obtain
\begin{equation}
\nu_\gamma^2
=
-\bar{\mathcal T}_{rr}-3\bar\omega^2
=
-\frac{\bar R_{r\bar k r\bar k}}{\bar g_{rr}}
-3\bar\omega^2.
\label{eq:rotating_conformal_curvature_relation}
\end{equation}
Although the radial tidal curvature and screen rotation
may vary with polar angle, this combination is constant
along the critical orbit and equals
$\rho_\gamma^2H_\gamma^2$.

On the branch with increasing polar angle, the polar
equation is
\begin{equation}
\frac{d\theta}{d\tau}
=
\sqrt{\rho_\gamma^2-a^2\sin^2\theta}.
\label{eq:rotating_conformal_polar}
\end{equation}
Thus, the affine parameter for a polar half-orbit is
\begin{equation}
\begin{split}
\Delta\tau_\gamma
&=
\int_0^\pi
\frac{d\theta}
{\sqrt{\rho_\gamma^2-a^2\sin^2\theta}}
\\
&=
\frac{2K(m)}{\rho_\gamma},
\qquad
m\equiv\frac{a^2}{\rho_\gamma^2}.
\end{split}
\label{eq:rotating_conformal_half_period}
\end{equation}
The growing radial mode is amplified by
$\exp(\nu_\gamma\Delta\tau_\gamma)$ over this interval.
Its photon-ring Lyapunov exponent is therefore
\begin{equation}
\begin{split}
\gamma
&=
\int_0^\pi
\frac{
\sqrt{-\bar{\mathcal T}_{rr}-3\bar\omega^2}
}{
\sqrt{\rho_\gamma^2-a^2\sin^2\theta}
}\,d\theta
\\
&=
\nu_\gamma\Delta\tau_\gamma
=
2K(m)H_\gamma.
\end{split}
\label{eq:rotating_conformal_gamma}
\end{equation}
This reproduces the exponent obtained from the
Hamilton--Jacobi equations. In the nonrotating limit,
$\bar\omega=0$ and $2K(0)=\pi$, recovering
$\gamma=\pi H_\gamma$.

Thus, in the geometrically defined radial--azimuthal
screen, the photon-ring exponent satisfies
$$
\gamma^{\,2}
=
-(\Delta\tau_\gamma)^2
\left(
\bar R_{\hat r\bar k\hat r\bar k}
+3\bar\omega^2
\right),
$$
where
$$
\bar R_{\hat r\bar k\hat r\bar k}
\equiv
\bar R_{\mu\nu\alpha\beta}
\bar e^\mu{}_{(\hat r)}\bar k^\nu
\bar e^\alpha{}_{(\hat r)}\bar k^\beta
$$
is the radial null tidal curvature of the
conformal metric. This scalar contraction is independent
of the coordinates used to describe the spacetime.
The additional contribution from the rotation of
the screen along the null geodesic is determined by $\bar\omega$
which is likewise a coordinate scalar for the chosen
screen.
The relative spacing of photon rings therefore
constrains a specific combination of radial tidal
curvature and screen rotation in the conformal geometry.

\section{Conclusion}
\label{sec:conclusion}

In this work, we established an explicit connection between
the photon-ring Lyapunov exponent and spacetime curvature
for polar observers in a broad class of stationary,
axisymmetric spacetimes with separable geodesic motion. 
By comparing the linearized geodesic equations with the
geodesic-deviation equation, we related this exponent
to the tidal tensor, which is the projection of the Riemann
tensor along the photon trajectory onto directions
transverse to its propagation. This construction connects
the relative radii of rings in an observer's image to
the tidal effect near the critical photon orbit in a model agnostic way.

In the nonrotating limit, the measured Lyapunov exponent directly constrains the radial component of the tidal tensor, the normalized radial projection of the Riemann
tensor along the critical null geodesic,
$R_{rkrk}/g_{rr}$. Thus, the relative separations of
successive photon rings encode information about a
specific curvature projection. In rotating spacetimes,
the relation constrains the radial tidal curvature together with the contribution from frame dragging. Accumulating this growth over a polar half-orbit reproduces the observable exponent and recovers the nonrotating result as the spin vanishes. 
The observable thus constrains a definite combination
of radial tidal curvature and screen rotation.
These relations give photon-ring measurements a
concrete geometric interpretation and make the effort
to measure the Lyapunov exponent a direct observational test of the tidal instability predicted by strong-field spacetime models

This connection requires neither Einstein's field
equations nor a specified alternative theory of gravity. Under our geometric assumptions, the result follows from how neighboring light rays separate as they follow null geodesics. An event horizon is likewise unnecessary: within the assumptions of our analysis, the same reasoning applies to sufficiently compact horizonless objects possessing an unstable photon orbit accessible to escaping light rays. Such orbits can occur around ultracompact stellar configurations as well as black holes. The construction therefore relates lensing to geometry independently of the field equations used to determine that geometry.

The present analysis is restricted to polar observers in the Johannsen family and relies on separable geodesic motion. Extending the curvature relation to
nonpolar observers and nonintegrable spacetimes remains an important direction for future work. 
More broadly, these results illustrate how selected aspects of spacetime geometry can be inferred from a restricted family of observable null rays. Photons forming successive rings spend progressively longer near the same critical orbit, and the asymptotic spacing of their images records the instability accumulated there. This spacing constrains a definite combination of tidal curvature and screen rotation over a half-orbit. Recovering this geometric information does not require knowledge of all null trajectories or a reconstruction of the full spacetime metric: it is encoded in the relative arrangement of the strongly lensed images that reach a distant observer.

\begin{acknowledgments}
\section{acknowledgments}
The Perimeter Institute for Theoretical Physics partially supported this work. Funding for research at the institute is provided by the Department of Innovation, Science and Economic Development Canada, and the Ministry of Economic Development, Job Creation and Trade of Ontario, both of which are branches of the Government of Canada.  Additionally, A.E.B. receives further financial support for this research through a Discovery Grant from the Natural Sciences and Engineering Research Council of Canada.
\end{acknowledgments}

\newpage
\appendix

\section{Tidal Growth in a Nonrotating Spacetime}
\label{app:nonrotating_tidal}

We now provide the steps connecting the radial tidal eigenvalue to the Lyapunov exponent in the nonrotating limit. When \(a=0\), the screen connection vanishes and the tidal matrix is constant along the critical orbit. Its radial eigenvalue is
\begin{equation}
t_r
=
\frac{r_\gamma^4}
{\widetilde\Sigma_\gamma^{,2}N_\gamma}
\frac{N_\gamma''}{B_\gamma^2}.
\label{eq:appendix_radial_eigenvalue}
\end{equation}
For an unstable orbit \(N_\gamma''<0\), so \(t_r<0\). The radial screen equation is
\begin{equation}
\ddot\xi^{(\hat r)}
=
-t_r\xi^{(\hat r)},
\end{equation}
and its growing solution is
\begin{equation}
\xi^{(\hat r)}(\lambda)
=
v_r e^{\sqrt{-t_r}\,\lambda}.
\label{eq:appendix_radial_solution}
\end{equation}

The physical screen component and the coordinate radial deviation are related by
\begin{equation}
\xi^{(\hat r)}
=
\sqrt{g_{rr}}\,\delta r.
\label{eq:appendix_screen_coordinate}
\end{equation}
Since \(g_{rr}\) is constant along the nonrotating critical orbit,
\begin{equation}
\delta r(\lambda)
=
\frac{v_r}{\sqrt{g_{rr}}}
e^{\sqrt{-t_r}\,\lambda},
\end{equation}
and hence
\begin{equation}
\frac{d\delta r}{d\lambda}
=
\sqrt{-t_r}\,\delta r.
\label{eq:appendix_affine_growth}
\end{equation}

In the nonrotating limit, the polar equation of motion is
\begin{equation}
\frac{d\theta}{d\lambda}
=
\frac{\sqrt{Q_\gamma}}{\widetilde\Sigma_\gamma}.
\label{eq:appendix_theta_motion}
\end{equation}
We choose the branch with \(d\theta/d\lambda>0\). The critical-orbit relations give
\begin{equation}
Q_\gamma
=
\frac{r_\gamma^2}{N_\gamma^2}
=
\frac{1}{(N_\gamma')^2},
\qquad
\sqrt{Q_\gamma}
=
\frac{r_\gamma}{N_\gamma}
=
\frac{1}{N_\gamma'}.
\label{eq:appendix_critical_Q}
\end{equation}
Dividing \autoref{eq:appendix_affine_growth} by \autoref{eq:appendix_theta_motion} therefore gives
\begin{equation}
\frac{d\delta r}{d\theta}
=
\widetilde\Sigma_\gamma N_\gamma'
\sqrt{-t_r}\,\delta r.
\label{eq:appendix_theta_growth}
\end{equation}
Comparison with \autoref{eq:gamma_theta} identifies
\begin{equation}
\gamma_\theta
=
\widetilde\Sigma_\gamma N_\gamma'
\sqrt{-t_r}.
\label{eq:appendix_local_gamma}
\end{equation}

Substituting \autoref{eq:appendix_radial_eigenvalue} and using \(r_\gamma=N_\gamma/N_\gamma'\), we find

\begin{equation}
\gamma_\theta
=
\widetilde\Sigma_\gamma N_\gamma'
\sqrt{
-\frac{r_\gamma^4N_\gamma''}
{\widetilde\Sigma_\gamma^{,2}N_\gamma B_\gamma^2}}
\nonumber
=
\frac{N_\gamma^{3/2}}{N_\gamma'}
\sqrt{-\frac{N_\gamma''}{B_\gamma^2}}
=
H_\gamma.
\label{eq:appendix_gamma_equals_H}
\end{equation}
Thus the tidal calculation reproduces the local instability obtained by directly linearizing the radial geodesic equation.

In a nonrotating spacetime, $\gamma_\theta$ is constant along the critical orbit. Integrating over an angular interval of length $\pi$ gives
\begin{equation}
\gamma
=
\int_{\theta_0}^{\theta_0+\pi}
\gamma_\theta\,d\theta
=
\pi\widetilde\Sigma_\gamma N_\gamma'
\sqrt{-t_r}
=
\pi H_\gamma.
\label{eq:appendix_gamma_final}
\end{equation}
This agrees with \autoref{eq:gamma}, since $m=0$ and $2K(0)=\pi$.

\section{Radial Deviation in the Conformal Screen}
\label{app:conformal_radial_deviation}

Here we derive the coupled radial equation
\autoref{eq:rotating_conformal_coupled}
and its decoupled form
\autoref{eq:rotating_conformal_decoupled}.
We work with the conformal metric
$\bar g_{\mu\nu}=g_{\mu\nu}/\widetilde\Sigma$,
for which $\tau$ is an affine parameter and
$\bar k^\mu=dx^\mu/d\tau$.
All barred quantities are constructed using this
metric and its connection.
Throughout this appendix, dots denote derivatives
with respect to $\tau$, and
$D_\tau\equiv\bar\nabla_{\bar{\boldsymbol{k}}}$.

We denote the screen components by
$$
\bar\xi=
\begin{pmatrix}
X\\
Y
\end{pmatrix},
\qquad
X=\bar e_{(\hat r)\mu}\xi^\mu,
\qquad
Y=\bar e_{(\hat\phi)\mu}\xi^\mu.
$$
Here $\delta r$ and $\delta\phi$ denote the
coordinate components of the screen-projected
deviation, so that
$$
X=\sqrt{\bar g_{rr}}\,\delta r,
\qquad
Y=\sqrt{\bar g_{\phi\phi}}\,\delta\phi.
$$

The conformal version of
\autoref{eq:screen_rotating} is
$$
\ddot{\bar\xi}
+2\bar\Omega\dot{\bar\xi}
+\left(\dot{\bar\Omega}+\bar\Omega^2\right)\bar\xi
=-\bar{\mathcal T}\bar\xi,
$$
where
$$
\bar\Omega=
\begin{pmatrix}
0&-\bar\omega\\
\bar\omega&0
\end{pmatrix},
\qquad
\bar{\mathcal T}=
\begin{pmatrix}
\bar{\mathcal T}_{rr}
&\bar{\mathcal T}_{r\phi}\\
\bar{\mathcal T}_{r\phi}
&\bar{\mathcal T}_{\phi\phi}
\end{pmatrix}.
$$
As in the main text, the subscripts $r,\phi$
on $\bar{\mathcal T}$ shows orthonormal screen
directions rather than coordinate components.
Since $\bar\Omega^2=-\bar\omega^2 I_2$, the radial
component of the screen equation is
$$
\begin{aligned}
\ddot X
={}&
\left(\bar\omega^2-\bar{\mathcal T}_{rr}\right)X
+2\bar\omega\dot Y\\
&+
\left(\dot{\bar\omega}
-\bar{\mathcal T}_{r\phi}\right)Y.
\end{aligned}
$$
This reproduces
\autoref{eq:rotating_conformal_coupled}.

To eliminate $\dot Y$, we use conservation of
azimuthal angular momentum.
Let $\boldsymbol{\Phi}$ be the axial Killing vector of the conformal metric. Along the critical orbit,
$$
L_z=\bar g_{\mu\nu}\Phi^\mu\bar k^\nu=0,
\qquad
\Phi^\mu=s\,\bar e^\mu{}_{(\hat\phi)}.
$$
The first variation of $L_z$ along the geodesic
is
$$
\begin{aligned}
\delta L_z
={}&
\bar g(\bar\nabla_{\boldsymbol{\xi}}\boldsymbol{\Phi},\bar{\boldsymbol{k}})
+\bar g(\boldsymbol{\Phi},\bar\nabla_{\boldsymbol{\xi}}\bar{\boldsymbol{k}})\\
={}&
\bar g(\boldsymbol{\Phi},D_\tau\boldsymbol{\xi})
-\bar g(D_\tau\boldsymbol{\Phi},\boldsymbol{\xi}).
\end{aligned}
$$
The second equality follows from the Killing
equation and
$\bar\nabla_{\boldsymbol{\xi}}\bar{\boldsymbol{k}}=\bar\nabla_{\bar{\boldsymbol{k}}}\boldsymbol{\xi}$,
which holds because $[\bar{\boldsymbol{k}},\boldsymbol{\xi}]=0$.

The screen projections of the derivatives are
$$
\begin{aligned}
(D_\tau\xi)
={}&
(\dot X-\bar\omega Y)\bar e_{(\hat r)}
+(\dot Y+\bar\omega X)\bar e_{(\hat\phi)},\\
(D_\tau\Phi)
={}&
-s\bar\omega\,\bar e_{(\hat r)}
+\dot s\,\bar e_{(\hat\phi)}.
\end{aligned}
$$
It follows that
$$
\delta L_z
=s\left(\dot Y+2\bar\omega X\right)-\dot s\,Y.
$$
which we know $L_z=0$, therefore $\delta L_z=0$. Thus, it gives
$$
\dot Y
=-2\bar\omega X+\frac{\dot s}{s}Y.
$$

Because the spacetime is axially symmetric, its geometry is unchanged by that rotation. The rotated path is therefore another valid photon trajectory, with the same affine parameter. we now have two neighboring photon trajectories. The vector describing their small separation is $\boldsymbol{\Phi}$.
Its screen components are
$$
X_\Phi=0,
\qquad
Y_\Phi=s.
$$
Inserting these components into the coupled
radial equation yields
$$
0
=2\bar\omega\dot s
+\left(\dot{\bar\omega}
-\bar{\mathcal T}_{r\phi}\right)s.
$$
Thus,
$$
\bar{\mathcal T}_{r\phi}
=\dot{\bar\omega}
+2\bar\omega\frac{\dot s}{s}.
$$

Substituting the angular-momentum constraint
into the coupled radial equation now gives
$$
\begin{aligned}
\ddot X
={}&
-\left(\bar{\mathcal T}_{rr}
+3\bar\omega^2\right)X\\
&+
\left(
\dot{\bar\omega}
-\bar{\mathcal T}_{r\phi}
+2\bar\omega\frac{\dot s}{s}
\right)Y.
\end{aligned}
$$
The coefficient of $Y$ vanishes by the identity
derived from the axial Killing field, leaving
$$
\ddot X
=-\left(
\bar{\mathcal T}_{rr}+3\bar\omega^2
\right)X.
$$
This is \autoref{eq:rotating_conformal_decoupled}.

Finally, the conformal radial metric coefficient
is
$$
\bar g_{rr}=\frac{B^2}{r^2N^2},
$$
which is constant along the critical orbit
$r=r_\gamma$.
Therefore,
$X=\sqrt{\bar g_{rr}}\,\delta r$
and $\delta r$ have the same growth rate with
respect to $\tau$.
For the growing mode at fixed critical conserved
quantities considered in
\autoref{eq:rotating_conformal_radial_growth},
comparison with the decoupled radial equation gives
$$
\nu_\gamma^2
=-\bar{\mathcal T}_{rr}-3\bar\omega^2,
$$
recovering
\autoref{eq:rotating_conformal_curvature_relation}.
\newpage

\bibliographystyle{aasjournal}
\bibliography{references}

\end{document}